\documentclass[a4paper,twocolumn,11pt,unpublished]{quantumarticle}
\pdfoutput=1
\usepackage[utf8]{inputenc}
\usepackage[english]{babel}
\usepackage[T1]{fontenc}
\usepackage{amsmath}
\usepackage{hyperref}

\usepackage[parfill]{parskip} 

\usepackage{amsthm,  amssymb, latexsym, xcolor}
\usepackage{array}
\usepackage{verbatim} 
\usepackage{braket, physics}

\usepackage{graphicx}
\usepackage{wrapfig} 
\usepackage{dcolumn}
\usepackage{bm}

	\newcommand{\eps}{\varepsilon}
	\newcommand{\sidechannel}{I_{\mathrm{SC}}}
	
	\DeclareMathOperator\id{id}

	 \renewcommand{\H}{\mathcal{H}} 
	 
		\newtheorem{lemma}{Lemma}
	\newtheorem{definition}{Definition}

\begin{document} 
\title{An epsilon-framework analysis of the split-trust AY19 protocol}

\author{Ryan Parker}
\affiliation{Arqit Ltd, London, UK}
\affiliation{Vodafone Group, London, UK}
\orcid{0000-0002-0440-1034}

\author{Daniel Shiu}
\affiliation{Arqit Ltd, London, UK}
\affiliation{Department of Mathematics, University of Manchester, UK}
\orcid{0000-0002-0686-7401}

\author{Sophie Stevens}
\affiliation{Arqit Ltd, London, UK}
\orcid{0009-0002-1941-2710}

\maketitle

\begin{abstract}
We present a prepare-and-measure Quantum Key Distribution protocol, AY19, that establishes a shared secret between two receivers which is distributed using a transmitter. 
AY19 extends BB84 to an adversarial \emph{split-trust} model. 
In this threat model, we consider two types of attacker: an adversary (external to the transmitter and receivers) with access to a universal quantum computer or an internal adversary (namely the transmitter) with access only to the prepared quantum states. We show that the protocol is secure if only one such adversary is present. This split-trust model enables a weaker trust assumption than standard prepare-and-measure QKD protocols, such as BB84. 
We quantify security as per the Portmann-Renner epsilon-framework and derive secure key rates. The secure key rate for AY19 compares favourably to that of the BBM92 entanglement-based protocol; our key rate is weaker than the BB84 secure key rate, but with a relaxation of the trust assumptions. 
This marks a new direction for quantum communications protocols in keeping with cybersecurity's zero-trust philosophy. 
\end{abstract}

\section{Introduction}
Quantum key distribution (QKD) is a communications protocol that allows two or more parties (Alice and Bob) to share a secure (secret) key which is agreed over an insecure channel \cite{Pirandola2020, Xu2020, Lo2014}. Reliant on the laws of quantum physics, a perfect implementation of QKD boasts provable information theoretic security. This ideal realisation is unrealistic in practice \cite{Zapatero2025, Jain2011, Koehler2020, Lucamarini2015, Lydersen2010}. 
However, any adversary (Eve) on the communications channel can be identified and quantifiably accounted for \cite{Gerhardt2011}. This includes an adversary with limitless computational power, such as a universal quantum computer \cite{Campbell2017, Tacchino2020}. 

There are a variety of QKD protocols that broadly fall into two categories: prepare-and-measure (such as BB84 \cite{BB841984}) or entanglement-based (BBM92 \cite{BBM921992}, E91 \cite{Ekert1991}). 
Prepare-and-measure protocols and some entanglement-based protocols rely on evaluation of the quantum bit error rate (QBER) of the channel to ensure the security of the shared key; other entanglement-based protocols (such as E91) require a violation of the Bell Inequality to guarantee security \cite{Scarani2009}. 
Prepare-and-measure schemes typically offer higher secure key generation rates than entanglement-based schemes \cite{Li2023}, but this comes at the expense of transmitter trust \cite{Sharma2021}. Conversely, entanglement-based protocols allow the receivers to remove all trust from the transmitter module;  indeed, it can be assumed that the transmitter is entirely under the control of an adversary \cite{Tang2016, Cao2021}. 
A further class of QKD protocols include measurement-device-independent QKD (MDI-QKD \cite{Braunstein2012, Lo2012}) in which the measurement devices are allowed to be untrusted (such as twin-field QKD \cite{Lucamarini2018}). Another class is device independent (DI-QKD \cite{Mayers1998}) in which all transmitters and receivers are assumed to be untrusted; DI-QKD \cite{Mayers1998} requires an observation of a Bell-inequality violation to detect non-local correlations \cite{Gonzales2021, Holz2020}.
Prepare-and-measure QKD protocols are the most technologically viable at the time of writing (with respect to secure key rate output), and thus are the most applicable to immediate use for secure key delivery to end-users \cite{Shannon2020}.
 Future-term QKD protocols, such as DI-QKD, are considered the “gold standard” for QKD, but are far from yet being practical, especially at long distances \cite{Cao2022, Zapatero2023}. 
 
QKD security proofs (based on the epsilon framework \cite{Renner2008, Portmann2014, Portmann2021}) determine the security value $\epsilon$ as the maximum probability of a security failure \cite{Ferradini2025}.
In practice, the triangle inequality allows us to bound $\epsilon$ as the sum of all failure probabilities in each step of the QKD protocol, including quantum state transmission and key post-processing \cite{Yuen2016, Fung2010}; this additive composability ignores the possibility of Bayesian correlation between the various epsilon values: e.g. a probability of failure at step $n$ given that no failure was observed at step $n-1$ of the protocol. 
We highlight from \cite{Ferradini2025} that $\epsilon$ should be chosen to be consistent with the failure probability of other components in the system.

In general, such composable security proofs for QKD evaluate three $\epsilon$ values \cite{Renner2005}: correctness ($\epsilon_{\text{cor}}$) which quantifies the probability that Alice and Bob generate the same secure key; secrecy ($\epsilon_{\text{sec}}$) which quantifies how much information the eavesdropper has about the shared key; and robustness ($\epsilon_{\text{rob}}$) which captures the probability that Alice and Bob do not abort the protocol due to non-adversarial noise, such as failure of error correction.  
Derivations of the secure key length for QKD protocols must be rigorously calculated to ensure that all information that Eve may possess on the final key is removed via the privacy amplification stage of the protocol. Such analyses are often mathematically complex, particularly in deriving the finite-size key length as opposed to an asymptotic (infinite) key length, but are well understood in the field 
\cite{Wiesemann2026, Mannalath2025, Kamin2026, Portmann2014, Cai2009}.

In this paper we introduce a new prepare-and-measure QKD protocol that we call AY19\footnote{AY19 is named after our colleague Andrew Yeomans, who died in 2022. He was a pioneer in the early stages of the creation of this protocol.}. AY19 uses a split-trust security model to relax requirements regarding transmitter trust. We prove that this protocol can securely produce a key of finite length based on the $\epsilon$-security framework. We quantify $\epsilon$ using smooth min-entropy \cite{Renner2005}; we remark that alternative proof methods exist and refer to the introduction of \cite{Kamin2026} for a brief but thorough exposition of alternative proof methods.   

Split-trust is adopted widely within cybersecurity to lessen the security assumptions of a protocol, by removing the need to fully trust certain components within the system performing the protocol. This concept is weaker than DI-QKD, but can be viewed as practical compromise \cite{Corrigan2019, Denzel2018}. Split-trust also offers  redundancy within a communications network by avoiding single points of failure \cite{SplitTrust2015}; for example, if in a two-channel communications protocol one of the communications channels performing the protocol is intercepted by an adversary then, provided the other communications channel remains secure, the two-channel protocol remains secure in our split-trust threat model. 

The paper is structured as follows: in Section~\ref{sec:protocol} we give a step-by-step overview of the AY19 protocol; Section~\ref{sec:splittrust} describes the split-trust security model and our assumptions; mathematical preliminaries are given in Section~\ref{sec:prelim}, necessary for the derivation of the finite-size key length of AY19 for decoy states in Section~\ref{sec:keylength}; Section~\ref{sec:skr} presents a numerical analysis of the asymptotic secure key rate, with comparisons to the secure key rates of BB84 and BBM92; lastly, Section~\ref{sec:conc} gives our conclusions and future directions for the AY19 protocol.

\section{Protocol Description}\label{sec:protocol}
In this section we detail the protocol AY19. We point out where this protocol differs from BB84. We have three parties: Alice, the quantum state transmitter; Bob and Carol, the quantum state receivers who only share a classical communication channel. 
 The secure key will be agreed between Bob and Carol. For ease of comprehension, we assume that the quantum states transmitted are photons; this assumption can be removed. Similarly, AY19 can be performed with a true single photon source; we describe here the decoy-state form of AY19. 

\begin{figure}[h!]
  \caption{Protocol topology of AY19; Alice transmits quantum states to Bob and Carol over a quantum communications channel; Bob and Carol then communicate with each other over a classical communications channel to agree a secure key.}
 \includegraphics[width=0.48\textwidth]{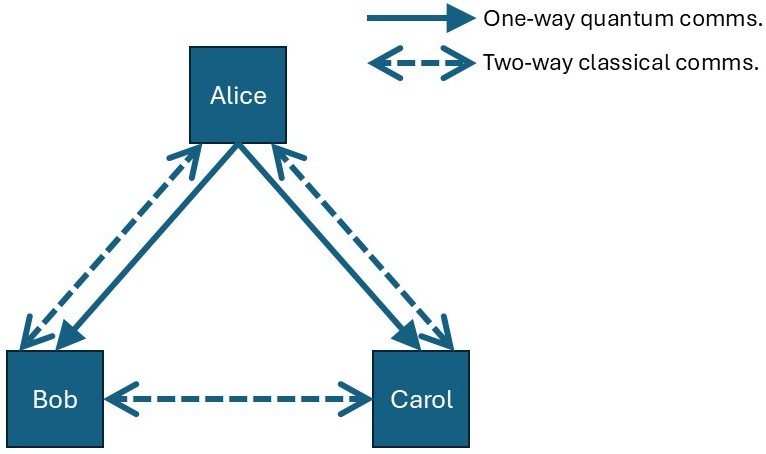}
 \label{fig:protocoltopology}
 \centering
\end{figure}

Figure~\ref{fig:protocoltopology} describes the topology of the protocol. 

The protocol sequence is as follows:

\begin{enumerate}
\item {\bf State preparation and transmission (Alice and Bob): }
Alice uniformly randomly assigns 
a basis  $u_A\in \{X,Z\}$
 and bit value $b_A \in\{0,1\}$ 
to an independently randomly chosen pulse intensity $\lambda\in\{\mu,\nu_1,\nu_2\}$, in which 
$\mu$, $\nu_1$ and $\nu_2$
 are the mean photon number signal, strong decoy and weak decoy states, respectively.  
Alice sends these encoded pulses to Bob.  
\item {\bf State reception and sifting (Alice and Bob): }
Bob receives the encoded pulses and randomly measures each as $u_B\in\{X,Z\}$
 and obtains bit information $b_B\in\{0,1\}$.

For each bit measured by Bob, Alice publicly announces  the values $u_A$ and $\lambda$. If the state intensity sent from Alice was $\nu_1$ or $\nu_2$, she further announces $b_A$.
Importantly, unlike in BB84, Bob does not announce his $u_B$ or $b_B$ values to Alice.
\item {\bf State preparation and transmission (Alice and Carol): }Alice repeats Step 1 with a second receiver, Carol. Carol receives the encoded pulses and randomly measures each as 
$u_C \in \{X,Z\}$  
 and obtains bit information $b_C\in\{0,1\}$.
\item {\bf State reception and sifting (Alice and Carol): }
Alice repeats Step 2 but does so with Carol.  Again, importantly, Carol does not announce $u_C$ or $b_C$ 
 to Alice.  
\item {\bf Transmission of Bob’s unsifted string to Carol (Alice and Carol): }
Alice sends Carol an XOR of the bit-values of the signal pulses that Bob and Carol both simultaneously received in the state 
$u_B\in\{X,Z\}$
 – note that the simultaneity refers to the position of the bit value in Bob and Carol’s separate measured signal-state strings.  
Carol then performs an XOR of this string with her signal-state string.
\item {\bf Signal-state string sifting (Bob and Carol): }
Bob and Carol now perform basis and state type sifting on their separate signal-state strings.
Let $I_B$  (respectively $I_C$) denote the indices of the bits in Bob’s (Carol’s) received signal-state string that correspond to Alice sending in the $X$ basis and Bob (Carol) measuring in the $X$ basis. They then sift to retain bits with indices in $I_B\cap I_C$
 to obtain a shared string (with errors) in each basis. Repeat for the $Z$ basis.  
Bob and Carol perform the same bit interleaving (random permutation) methodology to evenly distribute errors throughout their shared string in each basis. The permutation is communicated from Bob to Carol.
\item {\bf Error Correction (Bob and Carol): }
Bob sends to Carol error correction syndromes for each basis ($X$ or $Z$) from the shared bit interleaved string. Carol corrects her corresponding string accordingly.  
\item {\bf Parameter Estimation (Bob and Carol): }
Bob and Carol separately perform parameter estimation to individually estimate a lower bound on the probability of single photon signal state receptions for each basis, as well as an upper bound of the probability of single photon phase errors for each basis. The data which Bob (Carol) uses are receptions measured in the same basis in which they were prepared by Alice. 
Bob sends Carol the two probabilities calculated above, for each basis.  
Carol determines the final secure key length (using her estimates above and those which Bob sent to her) and informs Bob of the result.  
\item {\bf Privacy Amplification (Bob and Carol): }
Bob and Carol perform privacy amplification to reduce their strings down to secure lengths as calculated by Carol in parameter estimation.  
Bob sends a verification tag to Carol, to ensure that the final strings are identical. 
\end{enumerate}

Note that there is some flexibility in the order of some of these steps; for example, parameter estimation can be performed before signal-state string sifting.   

\section{Split-trust security and assumptions}\label{sec:splittrust}
\subsection{AY19 Threat Model}\label{sec: arq19 threat}
\begin{figure}[h!]
  \caption{Split-trust scenarios in AY19: the left-hand side represents Model 1 (quantum adversary) and the right-hand side represents Model 2 (access to everything except the classical communication channel between Bob and Carol).}
 \includegraphics[width=0.48\textwidth]{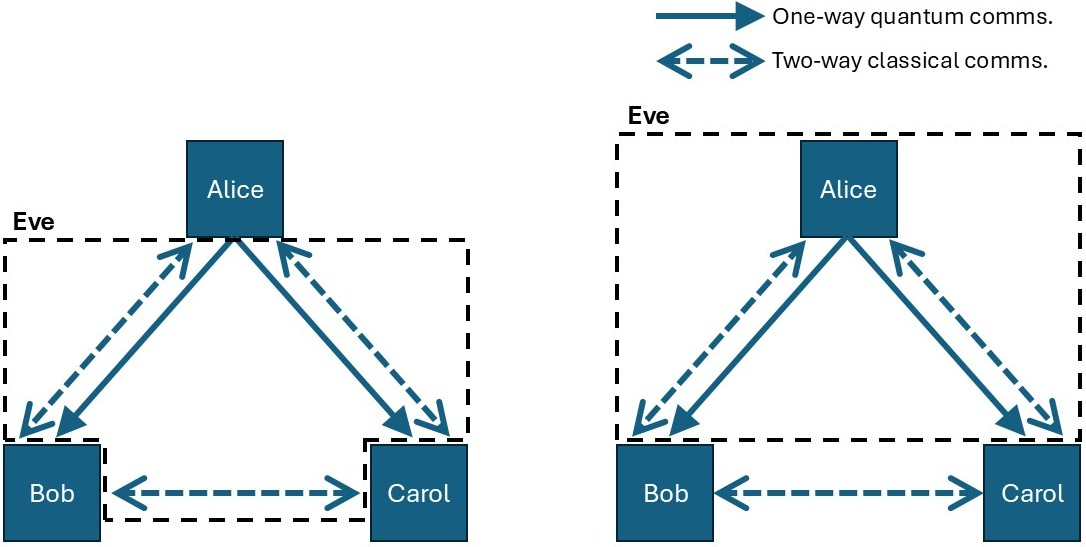}
 \label{fig:splittrust}
 \centering
\end{figure}

In AY19 we assume a split-trust threat model:
\begin{enumerate}
\item the adversary has an interface everywhere except for the internal memory of the quantum state distributor (Alice); or 
\item the adversary has an interface at the internal memory of the quantum state distributor (Alice) but has no access to the classical channel over which the two endpoints (Bob and Carol) communicate.
\end{enumerate}
Note that these two adversarial models complement each other: the first model is the typical adversary considered in QKD, in which Eve is able to perform an intercept-and-resend attack and also access all classical communications between Bob and Carol; the second model describes an adversary who can only access Alice's knowledge of quantum states -- this knowledge is excluded from the adversary in the first model.
The split-trust approach of AY19 is in keeping with the well-known cybersecurity principles of Defence in Depth and avoiding Single Points of Failure \cite{Cleghorn2013, nist2017}. In this paper we quantify the resilience of the system to the failure of particular components in information theoretic terms. Figure~\ref{fig:splittrust} represents the two different adversaries.

Model 1 encapsulates the typical adversary considered in quantum cryptography: the adversary (Eve) can perform all attacks on the quantum states as they are sent (including side-channel attacks) and she can access and manipulate the classical communications between the two endpoints. In particular, Eve learns the positions where both endpoints are measured in the correct basis and so she knows which bits constitute the input of privacy amplification. She does not necessarily know the values of these input bits - if the input bit was sent (to either party) as a copy of quantum states (e.g. a multi-photon burst), we assume that the adversary \emph{does} know the bit value; similarly we assume that the adversary is responsible for (and thus knows) any quantum bit errors that occur. The adversary does not know the bit values of the states at the point of preparation.

In Model 2, we consider an alternative adversary: although the adversary has full knowledge on the prepared quantum states, the lack of access to the classical communication channel between the two endpoints means that the adversary does not know the substring of data that will form the key. Since a random permutation on the unsifted key is applied (see Section~\ref{sec:protocol}, Step 6), this means that the adversary is reduced to guessing this random permutation, with the knowledge of the constituent ratio of ones and zeroes.  

In both threat models, we assume that any errors are due to adversarial action and that the adversary may gain information through well-characterised classical side channel leakage. 
An alternative interpretation of our split-trust model is that we have two adversaries of which at least one is honest.

Our goal is to determine a secure key length in the presence of either one (but not both) adversarial models. In both threat models we will analyse the maximal key length that is possible with a chosen security-epsilon; the final key length will be the minimum of these two values. 

We claim collective attack security in the AY19 protocol. We assume that the adversary’s strategy applies to each photon individually and that there is no information about the dependency of key bits that is available to the adversary. Although there may be weak dependency between the pulses sent, Renner's quantum hash lemma \cite{Renner2008} -- see also Lemma~\ref{lem: renner quantum leftover hash lemma} herein --  ensures that the adversary cannot exploit this after a universal hash function is applied. Hence an adversary cannot extract data through a collective attack. In turn, if a protocol is secure against collective attacks, it is also secure against individual attacks, and so we can claim this security too \cite{Biham1998}. 
We do not claim security against coherent attacks, but believe that such a claim could be possible based on recent works \cite{Tupkary2024, Wiesemann2026}. 

\subsection{Assumptions}
Throughout the paper we make a number of assumptions that are required for security or for our model. 
\subsubsection{Modelling Assumptions} 
Quantum states will be prepared and measured uniformly at random using orthogonal bases $X$ and $Z$.
We assume a two-decoy state protocol as introduced by Hwang \cite{hwang2003} and Lo \cite{lo2004} (see also Ma et al. \cite{ma2005}). This assumption can be removed by using a true single photon generator. We assume that the probability of a quantum state being transmitted \emph{and received} is independent of the polarisation within a basis choice. 

\subsubsection{Security Assumptions} 
We assume that our system is well-characterised. 
We assume that any randomness used within the protocol is generated by a true random number generator. Quantum states will be prepared and measured independently and randomly. We assume that a signal state or either decoy state is chosen independently and randomly. In this work we assume continuous phase randomisations of the quantum states. This assumption can be removed \cite{caoetal, Curras2024}. Similarly, we assume no detector bias.

\section{Preliminaries}\label{sec:prelim}
The trace norm form of the two operators $\rho, \rho'$ over a Hilbert space $\mathcal{H}$ captures the similarity between $\rho$ and $\rho'$ and is defined as:
	\begin{equation}\label{e:trace distance}
		\|\rho - \rho'\|_1 := \tr(\sqrt{(\rho - \rho')^\dagger (\rho - \rho')})\,.
	\end{equation}		 

Using the trace norm, we define smooth min-entropy, as introduced by Renner \cite{Renner2008}.
	\begin{definition}
		Let $\rho_{AB}$ be defined over the Hilbert space $\mathcal{H}_A \otimes \mathcal{H}_B$ and let $\sigma_B$ be defined over $\mathcal{H}_B$. The  min-entropy of $\rho_{AB}$ relative to $\sigma_B$ is 
		\[
		H_{\min}(\rho_{AB}|\sigma_B) = -\log_2 \lambda
		\]
		where $\lambda$ is the minimum real number such that $\lambda \id_A\otimes \sigma_B - \rho_{AB}$ is non-negative; $\id_A$ is the identity operator on $\mathcal{H}_A$. 
		
	Let $\eps\geq 0$. The $\eps$-smooth-min entropy of $\rho_{AB}$ relative to $\sigma_B$ is 
		\[
		H_{\min}^\eps (\rho_{AB}|\sigma_B):= \sup_{\bar{\rho}_{AB}} H_{\min} (\bar{\rho}_{AB}|\sigma_B)
		\]
		where the supremum is over all $\bar\rho_{AB}$ such that $\|\bar{\rho}_{AB} - \rho_{AB}\|_1 \leq \eps \tr(\rho_{AB})$ and $\tr(\bar{\rho}_{AB}) \leq \tr(\rho_{AB})$.
		
		Finally, the $\eps$-smooth min-entropy of $\rho_{AB}$ is
		\[
		H_{\min}^\eps(\rho_{AB}|B) := \sup_{\sigma_B} H_{\min}^\eps(\rho_{AB}|\sigma_B)
		\]
		where the supremum ranges over all density operators $\sigma_B\in \mathcal{H}_B$.		
	\end{definition}
		
Following the trace-distance criterion, Renner's Quantum Leftover Hash Lemma (Lemma 6.4.1 \cite{Renner2008}) determines the maximal length of secure output corresponding to a chosen secrecy epsilon. 
In our set-up, the transmitter (Alice) sends  quantum states to two receivers (Bob and Carol) in two orthogonal bases ($X$ and $Z$). Bob and Carol receive and measure the quantum states, then communicate over a classical channel with each other to reconcile their information. The key is derived separately in each basis. Without loss of generality, let us consider the derivation of the key length in the $X$ basis. Let Bob's (classical) string be denoted as $\rho_X\in \mathcal{H}_X$ and suppose that consists of $N$ bits. Let $\rho_Y\in \mathcal{H}_Y$ be Carol's string. 
Let $\mathcal{H}_E$ denote the adversary Eve's (quantum) system. Renner obtains an upper bound on the length of the final secret key material as follows:

\begin{lemma}[Quantum Leftover Hash Lemma, Renner \cite{Renner2008}]\label{lem: renner quantum leftover hash lemma}
	Let $\mathsf{IR}$ be an information reconciliation protocol that leaks $\mathsf{leak}_{IR}$ classical bits of information and let $\mathcal{F}:\{0,1\}^N\to \{0,1\}^l$ be a two-universal family of hash functions. Additionally, let 
	$\rho_{XYE}\in \mathcal{H}_X \otimes \mathcal{H}_Y\otimes \mathcal{H}_E$ be a density operator that is classical on $\mathcal{H}_X \otimes \mathcal{H}_Y$ and let $\eps', \eps''\geq 0$.

If $\mathsf{IR}$ is $\eps'$-secure on the distribution defined by $\rho_{XY}$ and if 
\begin{equation}\label{e:keylength}
	l\leq H_{\min}^{\eps}(\rho_{XE}|E) - \mathsf{leak}_{IR} - 2\log(\frac1{\eps})
\end{equation} 
for $\eps:= \frac23\eps''$, then the key output by post-processing is $(\eps'+\eps'')$-secure. 
\end{lemma}		 

In the above, $\rho_{XE} = \tr_{Y}(\rho_{XYE})$ .

Finally, we recall the binary entropy function:
\begin{equation}\label{eq:entropy}
h(p):= -p\log_2(p) - (1-p)\log_2(1-p)\,.
\end{equation}

\section{Key length equation}\label{sec:keylength}
We must derive a key length that is secure in both of the two scenarios of adversaries determined by our split-trust scheme. We will develop a secure key length in each scenario; in order to claim security in an epsilon-framework in this split-trust setting, we must take the minimum secure key length of the two adversarial situations. In the parameter regime that we consider, the minimum is achieved in the case of the quantum adversary (in which Eve is able to capture and manipulate quantum states with unlimited physical resources) and an honest Alice. This is due to the enormous effect on secure key length of communicating the error correction syndrome, which must be removed from the key length. The total epsilon value is the total of all epsilons involved.

\subsection{Key length with quantum adversary and honest quantum state transmitter}
In this threat model, we consider a quantum adversary, Eve, as described above: Eve can intercept and manipulate quantum states as well as the classical communication between Bob and Carol; Eve does not know the bit-value or basis of the quantum states before transmission. 
 
We assume that the error correction protocol chosen reveals $\mathsf{leak}_{EC}$ bits of information to the adversary (a directly observable parameter, typically the combined length of the syndrome and subsequent error correction verification) and we assume that error correction is $\eps_{EC}$-secure. Note that typically $\eps_{EC}$ denotes the failure probability of the error verification tag.

In addition to the epsilon contribution from error correction $\eps_{EC}$ and privacy amplification $\eps_{PA}$ mandated in the Quantum Leftover Hash Lemma (Lemma~\ref{lem: renner quantum leftover hash lemma} in this paper), the secrecy epsilon also includes a contribution from the quality of parameter estimation $\eps_{PE}$. Thus, the secrecy epsilon is $\eps_{EC} + \eps_{PE} + \eps_{PA}$. Note that the secrecy epsilon pertains only to the key extracted from a single basis.
 
 A conceptual difference to BB84 is that the information reconciliation is between Bob and Carol and involves: basis sifting, the XOR step, the information leaked during error correction and the probability that error verification fails. We assume that the adversary has access to basis sifting; since the XOR step is a one-time pad, no information is revealed. Hence (as in a typical implementation of BB84) $\eps_{EC}$ includes only the probability that error verification fails. 
 The XOR step has the important consequence of determining $\rho_{XE}$ as the partial trace of a larger quantum system. 

We will first derive an expression for the secure key length using privacy amplification, and then estimate the necessary parameters that arise in this derivation.

\subsubsection{Privacy amplification}
The final key is the output of a universal hash function. We apply Renner's quantum leftover hash lemma  (Lemma ~\ref{lem: renner quantum leftover hash lemma}) with $\eps' = \eps_{EC}$ and $\eps'' = \eps_{PA}$.

To evaluate the secure key length, we must upper-bound $H_{\min}^{\bar{\eps}}(\rho_{XE}|E)$. Let us write $E = E_Q E_C$ where $E_C$ denotes the system of any information lost to the adversary from all well-characterised classical side channel attacks considered; $E_Q$ denotes the remainder of the system $E$, in particular, all quantum information available to Eve. Note that the adversary's informational advantage from the information reconciliation step of the protocol is already accounted for in the key-length equation: $\mathsf{leak}_{IR}$ comprises of $\mathsf{leak}_{EC}^X$ bits for used for error correction in the $X$ basis and $k$ bits for the (length $k$) error verification tag; hence $E_C$ consists of the $\sidechannel$ bits lost through side channel leakages. We assume that we have estimated $\sidechannel$ with confidence $1-\eps_{SC}$, and the probability of a false estimate contributes to the parameter estimation epsilon.

By the chain-rule for smooth min-entropies:
\begin{align*}
H_{\min}^{\bar{\eps}}(\rho_{XE}|E) 
&\geq H_{\min}^{\bar{\eps}}(\rho_{XE}|E_Q) - H_{\max}(E_C)\\
&=
H_{\min}^{\bar{\eps}}(\rho_{XE}|E_Q) - \sidechannel\,.
\end{align*}
			 
We will decompose $\rho_{XE}$ into: (i) a system where both Bob and Carol received a single photon quantum state, $\rho_{XE}^s$ -- these transmissions are secure; (ii) transmissions where at least one of Bob or Carol detected a vacuum quantum state, and the other detected either a vacuum or a single photon quantum state, $\rho_{XE}^v$ -- these transmissions are also secure; (iii) at least one of Bob or Carol detected an emission of multiple quantum states, $\rho_{XE}^m$ -- these transmissions are insecure due to e.g. photon-splitting attacks. Thus, $\rho_{XE} = \rho_{XE}^s \otimes \rho_{XE}^{v} \otimes \rho_{XE}^{m}$. 

We now apply the super-additivity properties of smooth min-entropy:
Let $\bar{\eps} = \eps_1 + \eps_2 + \eps_3$ for $\eps_1,\eps_2,\eps_3>0$. Then
\begin{align*}
H_{\min}^{\bar{\eps}}\left(\rho_{XE}|E_Q\right) 
&= H_{\min}^{\bar{\eps}}\left(\rho_{XE}^{s} \otimes\rho_{XE}^{v}\otimes \rho_{XE}^{m}|E_Q\right)\\
& \geq
H_{\min}^{\eps_1}\left(\rho_{XE}^{s} |E_Q\right)
+ H_{\min}^{\eps_2}\left(\rho_{XE}^{v}|E_Q\right)\dots\\
&~~~~~~~\dots
+H_{\min}^{\eps_3}\left( \rho_{XE}^{m}|E_Q\right)\\
& \geq
H_{\min}^{\eps_1}\left(\rho_{XE}^s|E_Q\right)\,.
\end{align*}
In the second inequality, we use twice the fact that $H_{\min}^{\eps}(\rho_{AB}|B)\geq 0$ whenever $A$ is a classical system; intuitively this corresponds to Eve knowing $X$ in the case of multi-photon receptions. In the case of vacuum receptions, this is tantamount to assuming the pessimistic scenario in which there are no vacuum receptions (which would be recorded as dark counts). 

\subsubsection{Uncertainty relation for smooth entropies}
To evaluate $H_{\min}^{\eps_1}\left(\rho_{XE}^{s}|E_Q\right)$, we will apply the theory of the uncertainty relation for smooth entropies of Tomamichel and Renner \cite{tomamichelrenner} (see also \cite{TomamichelThesis}). This uncertainty relation describes a relation between smooth min-entropy and the more easily quantifiable smooth max-entropy.  

We describe this uncertainty relation, temporarily absconding from the notation specific to the protocol. 
Consider a quantum system $A$ with two POVMs acting on it: $\mathbb{X}$ and $\mathbb{Z}$ with elements $\{M_x\}$ and $\{N_z\}$ respectively. Let 
\begin{equation}\label{e:q}
q:= \log_2\frac1{c} \text{   where   }c:=\max_{x,z}\|\sqrt{M_x}\sqrt{N_z}\|_{\infty}^2\,.
\end{equation}
Let $\rho_{AB}$ be a bipartite state on Hilbert spaces $A$ and $B$. Let $\rho_{ABC}$ be any purification of $\rho_{AB}$. 
Let the (classical) register $X$ denote the post-measurement state of $A$ with respect to $\mathbb{X}$ and let $Z$ denote the post-measurement state of $A$ with respect to $\mathbb{Z}$.

Then, for any $\eps\geq 0$, the smooth-entropy uncertainty principle states that:
\begin{equation}\label{e:uncertainty}
H_{\min}^{\eps}(\rho_{XB}|B) + H_{\max}^{\eps}(\rho_{ZC}|C) \geq q. 
\end{equation}

We now return to the analysis and notation of the protocol. 
Let us consider an equivalent \emph{hypothetical} version of the protocol as follows: we assume that it is theoretically possible to devise an apparatus for Bob and Carol that delays all measurements in a given basis until \emph{after} parameter estimation, but that produces the exact same measurement statistics as the actual protocol. 

The XOR step of the protocol would be implemented in this hypothetical protocol as follows: based on the announced parity bit value and her choice of measurement, Carol applies an operator $P\in\{\id, \sigma_X,\sigma_Z\}$ to adjust her received state. If the XOR value is 0, Carol does not need to `correct' her state to recover Bob's value (when they both measure in compatible bases) and so applies $\id$. In the case where the XOR value is 1, Carol applies the correction operator $\sigma_X, \sigma_Z$ to her state to swap $A$ and $D$ states, and similarly to swap $H$ and $V$ states. 

In our Gedankenexperiment, we begin with the state $\rho_{BE}$; this is the joint state between the adversary's system $E$ and $B$, the photons that are received by Bob where both Bob and Carol detect single photon quantum states from the signal source that were prepared and measured in the $X$ basis. Let $C$ be a purification of this state: $C$ contains all additional information on $\rho_{BE}$ to give a complete characterisation on it, namely Carol's quantum system.

Suppose that $B$ consists of $M_{X,1}$ such photons (i.e. single photon, sifted, signal states); $M_{X,1}$ is a quantity that will be estimated. 
The system $\H_X$  is the Hilbert space where Bob will record his measurements when quantum states were both sent and measured in the $X$-basis.
The system $\H_Z$  is the Hilbert space where Bob will record his measurements had the quantum states instead been sent and measured in the $Z$-basis.
Since we use orthogonal measurement bases, chosen randomly with equal probability, we take $q = 1$ in \eqref{e:uncertainty}.

Applying \eqref{e:uncertainty}, we obtain
\begin{align*}
H_{\min}^{\eps_1}\left(\rho_{XE}^s|E_Q\right) 
&\geq M_{X,1} - H_{\max}^{\eps_1}(\rho_{ZC}|C)  \\
&\geq M_{X,1}  - H_{\max}(\rho_{ZC}|C)\,.
\end{align*}

The quantity $H_{\max}(\rho_{ZC}|C)$ is upper bounded by the minimum number of additional bits of information about $Z$ needed to perfectly reconstruct $Z$ from $C$ \cite{tomamichelrenner}. This can be upper bounded by the logarithm of the maximum support of $Z$ conditioned on any value $C =c$.
The maximum support of $Z$ is precisely the number of instances where Bob and Carol both detected single photons from the signal source and at least one of them experienced a phase error. Let us denote this quantity by $W$: we will obtain an upper bound on $W$ of the form $(1+\delta)p_{BC}^U M_{X,1}$ with confidence $1-2\eps_{\text{phase}} - \eps_W$ as follows.

Let $p_{BC}$ be the probability that Bob or Carol experience a phase error given that they both have detected single photon states from the signal source. Let $e_{\text{ph}, B}$ (resp. $e_{\text{ph},C}$) be Bob's (resp. Carol's) phase error rate. Then 
\begin{equation}\label{eq:compounded}
p_{BC} = e_{\text{ph},B} + e_{\text{ph},C} - e_{\text{ph},B} e_{\text{ph},C}\,.
\end{equation}
We have $\mathbb{E}(W) = p_{BC}M_{X,1}$; moreover, an upper bound on $p_{BC}$ is given by $p_{BC}^U:=e_{\text{ph},B}^U + e_{\text{ph},C}^U - e_{\text{ph},B}^U e_{\text{ph},C}^U$, where the superscript $U$ denotes an upper bound on the phase error rate. We suppose that Bob and Carol each estimate upper bounds on their respective phase error rates with confidence $1-\eps_{\text{phase}}$. Hence an upper bound for $\mathbb{E}(W)$ is given by $p_{BC}^UM_{X,1}$. We now extract an upper bound for $W$.

Let $\tilde{W}\sim \mathsf{Binomial}(M_{X,1}, p_{BC}^U)$ be an auxiliary random variable that will model an upper bound on $W$. Using concentration inequalities suited to the binomial distribution (e.g. Chernoff's bound), we find an upper bound on $\tilde{W}$ with probability $1-\eps_W$ of the form $W^U:=(1+\delta_{\tilde{W}})\tilde{W}$. This will serve as an upper bound on $W$. It is important to choose a confident bound $\delta_{\tilde{W}} = \delta_{\tilde{W}}(M_{X,1}, p_{BC}^U)$ that is decreasing as a function of $M_{X,1}$. For example, the standard Chernoff approximation satisfies this property. Thus, $\delta_{\tilde{W}}$ is upper bounded by using $M_{X,1}^L$ in place of $M_{X,1}$; let us simplify notation and denote this upper bound as $\delta_W^U$. Thus we obtain an upper bound of $W$ with confidence $1-2\eps_{\text{phase}} - \eps_W$.

We defer further estimation of the quantity $M_{X,1}$, and now turn to the calculation of the logarithm of the maximum support of $Z$ conditioned on any value (of errors) $C=c$.
Given $z'$, there are at most $\sum_{w = 0}^{W^U} \binom{M_X}{w}$ corresponding values of $Z$ that can be reconstructed from $z'$. 
By standard analysis of binomial sums, we have $\sum_{w = 0}^{W^U}\binom{M_{X,1}}{w} < 2^{M_{X,1} h((1+\delta_W^U)p_{BC}^U)}$ where $h$ is the binary entropy function. 
We conclude that $H_{\max}(\rho_{ZC}|X) < \log_2\left(2^{M_{X,1}h((1+\delta_W^U)p_{BC}^U)}\right)= M_{X,1}h((1+\delta_W^U)p_{BC}^U)$.   

Then
\begin{align*}
H_{\min}^{\bar{\eps}}(\rho_{XE}|E_Q)& 
\geq 
M_{X,1}\left(1 - h\left((1+\delta_W^U)p_{BC}^U\right)\right)
\\
&\geq 
M_{X,1}^L\left(1 - h\left((1+\delta_W^U)p_{BC}^U\right)\right)\,.
\end{align*}

We conclude that a key of length 
\begin{widetext}
 \begin{equation}\label{e:keylengthfinal}
 M_{X,1}^L\left(1 - h\left((1+\delta_W^U)p_{BC}^{ U}\right)\right)  - \sidechannel  - \mathsf{leak}_{EC} - 2\log\left(\frac1{\frac23 \eps_{PA}}\right)
\end{equation} 
\end{widetext}
is $(\eps_{EC} + \eps_{PA} + \eps_{PE})$-secure, where $\eps_{PE} = \eps_M + \eps_W + 2\eps_{\text{phase}} + \eps_{SC}$. The length of the key is necessarily an integer, so we take the floor of \eqref{e:keylengthfinal}.

Note that the key created from Alice's $Z$ basis receptions can be similarly derived, making the necessary typographic changes. 

\subsubsection{Parameter estimation of $M_{X,1}$}
We estimate $M_{X,1}$ with confidence $1-\eps_M$. 
We assume that by methods identical to the parameter estimation stage in BB84 that Bob estimates a lower bound on the yield of single photons from the signal state received from Alice with confidence $1-\eps_B$, and that similarly Carol estimates an analogous lower bound with confidence $1-\eps_C$. This can be achieved for example by using the methods of Ma et al. \cite{ma2005} or the tightened version of Zhang et al. \cite{Zhangetal}.
These individual lower bounds are obtained using linear algebraic methods and concentration inequalities such as Chernoff's bound. These estimates are performed separately in each basis. Thus, Bob and Carol individually obtain a probability of receiving a single photon from the signal state in the $X$-basis, say $p_B$ and $p_C$ respectively. By independence, it follows that the probability of a position being a single photon from the signal state for \emph{both} Bob and Carol is then $p_Bp_C$. With a total of $N$ sifted bits, we thus expect there to be $p_Bp_CN$ sifted bits where both Bob and Carol received a single photon from the signal state. Using a concentration inequality, for example a Chernoff bound, we then translate this into a lower bound on the number of sifted bits where both parties received a single photon from the signal state; let us obtain this lower bound with confidence $1-\eps_{BC}$. Thus, with a total confidence of $ 1 - \eps_B - \eps_C - \eps_{BC}$ we have obtained a lower bound on $M_{X,1}$; we have $\eps_M = \eps_B + \eps_C + \eps_{BC}$. A similar argument yields a lower bound on $M_{Z,1}$.


	
	

\subsection{Key length with a dishonest randomness distributor}
In this setting, the adversary is the quantum state distributor and has maximal knowledge on all communication channels \emph{except} for a classical communication channel between Bob and Carol.
We assume that the quantum state distributor acts honestly: encodes photons uniformly at random; reveals the basis and intensity information for all receptions; reveals the bit information for the decoy states. Note that a dishonest quantum state distributor will not compromise the secrecy of the final key material; dishonesty will result in a higher observed quantum bit error rate (QBER).
This is because the subsequent analysis involves no parameter estimation.

\subsubsection{Epsilon analysis of the protocol}\label{sec: splittrust}
In this threat model, there are no epsilon contributions from authentication (since the quantum adversary cannot access the classical channel where it takes place) or parameter estimation (since no parameter estimation occurs). Privacy amplification contributes an epsilon $\eps_{PA}$ to quantify the proximity to the uniform distribution of the final agreed key material; we must also consider any (classical) side channel leakages that give the adversary additional information; i.e. a side channel that distinguishes whether Bob or Carol measured in the $X$ or $Z$ basis. Suppose that, with confidence $1-\eps_{SC}'$, the adversary learns a total of $\sidechannel'$ bits of information from side channel leakages. 
In this model therefore, the total epsilon contribution is $\eps_{PA} + \eps_{SC}'$.

\subsubsection{Key length equation}
To determine the key length, we again use Renner's quantum leftover hash lemma. Immediately we will apply the bound 
\[
H_{\min}^{\bar{\eps}}(\rho_{AE}|E) \geq H_{\min}(\rho_{AE}|E) 
\]
which follows from the definition of smooth min-entropy.
 
Let us consider the case where a key is extracted from bits where Bob measured in the $X$ basis. The same analysis will estimate the key length pertaining to the bits where Bob measured in the $Z$ basis. We make the assumption that the bit-interleaving step between Bob and Carol is uniformly random; since the details are exchanged over the classical channel, the adversary's knowledge on the input to the hash function is therefore restricted to knowing only the number of ones and zeroes that make up the string. 

Suppose that there are $R$ reception events where both Bob and Carol received quantum states from the signal source and matched with the basis choice of Alice  and that there are $z$ zeroes within this string. $R$ and $z$ are directly observable quantities. To ease calculations, we will assume that the adversary (Alice) knows $R$ and $z$ exactly (in reality, under the considered threat model, the adversary only has estimates on these quantities, since this information is communicated over the classical channel).

Let $\sidechannel'$ denote an upper bound (with confidence $\eps_{SC}'$) on the side channel leakage per bit that the adversary has, where side channel leakage here can only enable the adversary to learn whether either of Bob or Carol measured correctly or not (since the adversary already has all other information).

The adversary knows only the number of zeroes in the input of privacy amplification and any additional side channel information that reveals $\sidechannel'$ bits; an attack is thus reduced to guessing from the set of keys with this property. 

Hence, using standard bounds on binomial coefficients (see e.g. Cover and Thomas Sec 17.5 \cite{coverthomas}), we obtain that
\begin{align*}
H_{\min}(\rho_{AE}|E) &:= \sup_{\sigma_E}H_{\min}(\rho_{AE}|\sigma_E) \\
&\geq \log_2\binom{R-\sidechannel'}{z} \,.
\end{align*}
Note that the syndrome for error correction does not leak any information in this model.

Hence we conclude that in this adversarial model, a secure key of length
 \begin{equation}\label{e:keylengthfinal2}
 \log_2\binom{R-\sidechannel'}{z} -2\log(\frac1{\frac23\eps_{PA}})
 \end{equation}
can be extracted with epsilon $\eps_{PA}+\eps_{SC}'$.  

\subsection{Total key length}
The final key length is the minimum of \eqref{e:keylengthfinal} and \eqref{e:keylengthfinal2}, with a total epsilon of 
$\eps_{EC}+2\eps_{PA}+\eps_{PE}+\eps_{SC}'$. 

\section{Secure Key Rate: numerical results and discussion}\label{sec:skr}
Here we compare the AY19 protocol output, in terms of secure key rate per bit sent (from Alice) and compare this to the BB84 \cite{BB841984} and BBM92 \cite{BBM921992} QKD protocols.  

AY19, BB84 and BBM92 each exhibit different levels of trust in the transmitter modules: BB84 assumes full trust of the transmitter (and subsequent relay nodes, if applicable); BBM92 assumes a trustless transmitter node; AY19 is a split-trust protocol and so lies between BB84 and BBM92 with respect to transmitter trust. 

We use the (perfect) single photon source, non-decoy state, asymptotic secure key rate equations for BB84 \cite{BB841984} and AY19, and use the perfect entanglement source equation for BBM92 \cite{BBM921992}. We assume ideal error correction efficiency and no information lost through side-channel attacks. Hence we use the following key rate equations: 
\begin{align*}
R_{BB84} &=Y\left(1-2h(e_B)\right)\\ 
R_{AY19} & =\frac14 Y\left(1-2h(e_{BC} )\right) \\
R_{BBM92}& =Y^2 \left(1-2h(e_{BC} )\right)\,;
\end{align*}
where, $Y= \frac12 10^{-\eta/10}$ is the probability of a photon being both received and measured in the correct basis, given that a photon was transmitted with transmission loss (in dB) $\eta$; $e_B$ is the quantum bit error rate (QBER) of Bob’s received photons; $e_{BC}$ is the QBER of the shared string between the two receiver modules (Bob and Carol). The function $h$ is the standard binary entropy function defined in \eqref{eq:entropy}. 

In the following plots we assume that all transmission channels experience the same transmission loss and QBER (i.e. $e_A=e_B$). We compare secure key rates as a function of total QBER: note that total QBER for for BBM92 and AY19 comprises the compounded QBER from the quantum channel between Alice and Bob and the quantum channel between Alice and Carol, as in \eqref{eq:compounded}.
 
 \begin{figure}[h!]
 \caption{Secure Key Rate per bit sent as a function of the total QBER for transmission loss of 30 dB per channel. 
 BB84 yields the highest secure key rate, but requires full trust in Alice; BBM92 yields the lowest secure key rate but requires no trust in Alice. AY19 falls in between these two protocols, both in terms of secure key rate and trust assumptions. }
 \includegraphics[width=0.51\textwidth]{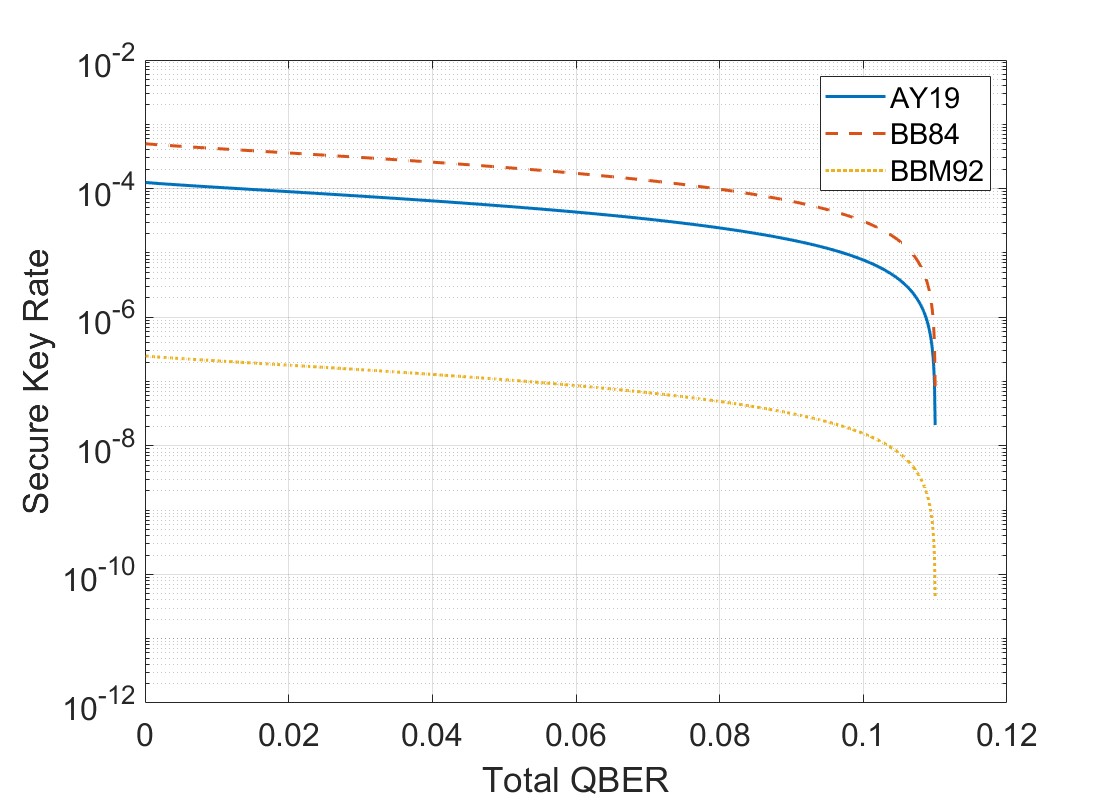}
 \label{fig:skr}
 \centering
\end{figure}
 
As can be seen from Figure~\ref{fig:skr}, it is clear for all values of QBER that the BB84 QKD protocol gives the highest secure key rate output, and the BBM92 QKD protocol gives the lowest. This of course is expected, as loss does not compound in BB84 due to the fact that BB84 is a single link protocol, in contrast to BBM92 in which losses do compound as a result of both receivers having to detect a photon from the same emitted entangled pair. Moreover, it is also evident that AY19 performs better than BBM92 for all QBER values at this level of transmission loss; again, this result is expected as losses also do not compound in AY19, despite being a dual-link protocol. The reason BB84 yields a higher secure key rate in comparison to AY19 is due to the AY19 secure key rate equation containing a factor of $\frac14$ to account for Bob and Carol needing to measure in the correct basis for bits in the same position in their string, which is not required in the BB84 protocol.  

Comparison of these plots gives a stark relation for secure key rate output against the security assumptions on protocol trust. BB84 offers the highest secure key rate but requires the highest amount of transmitter trust compared to BBM92, which exhibits lower secure key rate for zero transmitter trust; AY19 gives respectable secure key rate output whilst allowing for split-trust on the transmitter.

\section{Conclusions and Future Directions}\label{sec:conc}
This paper introduces the new protocol AY19 and calculates the secure key length that can be derived, in keeping with the epsilon-framework of security that is required for QKD implementations. 

AY19 has several advantages compared to BB84: most importantly from a cryptographic perspective, we benefit from a split-trust approach that enables a level of security protection against malign infrastructure. This use-case addresses a weakness in the trust that must be invested in intermediate nodes used to extend the geographical reach of terrestrial QKD systems, although we note that lower key rate of AY19 compared to BB84 renders this use-case more theoretical than practical. The split-trust scenario that we consider partitions the information that a dishonest adversary can access: we believe that in the second adversarial model, we can endow the adversary with more power; considering various split-trust models (and indeed applying them to other protocols) is a topic of further study. 
Split-trust is a qualitative cryptographic security concept that is in keeping with the cybersecurity principles of ``zero trust'' \cite{nistzerotrust}, 
(by shrinking the implicit trust zone)
and ``defence in depth'' \cite{Cleghorn2013} (an adversary must overcome both quantum mechanical barriers and access the quantum state distributor). 
Compared to BB84, AY19 redistributes the computational burden: in BB84, the computational abilities of the quantum state distributor and the quantum state receiver must be sufficiently advanced to perform error correction and privacy amplification; in AY19, error correction and privacy amplification are performed entirely on the side of the quantum state receivers, and the quantum state distributor is able to possess significantly less computational capabilities. Thus, this type of protocol is particularly suitable for satellite-to-ground QKD, in which Alice is a satellite and Bob and Carol are two ground stations.
Furthermore, AY19 can be extended to multi-end-user scenarios -- generating a secure key between multiple parties that remains unknown to the transmitter module -- although the key rate suffers greatly in this setting.

We demonstrate the collective security of AY19; we believe that this can be extended to coherent security and is a topic of future work. 

\section*{Acknowledgements}
AY19 is named after our colleague Andrew Yeomans, who died in 2022. He was the primary creator of this protocol. 
The patent on AY19 was granted to Arqit on 25th January 2022 by the UK Intellectual Property Office (Publication No. GB2590064). The authors thank Arqit for supporting this innovative research.

The authors thank Alex Koehler-Sidki and Carlo Page for a thorough reading of this paper and numerous invaluable conversations.

\section*{Author contribution statements}
Ryan Parker and Sophie Stevens contributed equally in the work on and writing of this paper. Daniel Shiu supervised this project and made valuable mathematical contributions. ChatGPT was used to find the references \cite{Wiesemann2026, Curras2024} and also to generate the doi links in the references.


\begin{thebibliography}{9}
\bibitem{Pirandola2020} Pirandola, S., Andersen, U.L., Banchi, L., Berta, M., Bunandar, D., Colbeck, R., Englund, D., Gehring, T., Lupo, C., Ottaviani, C. and Pereira, J.L., 2020. 
\href{https://doi.org/10.1364/AOP.361502}{Advances in quantum cryptography. Advances in optics and photonics, 12(4), pp.1012-1236.}

\bibitem{Xu2020} Xu, F., Ma, X., Zhang, Q., Lo, H.K. and Pan, J.W., 2020. 
\href{https://doi.org/10.1103/RevModPhys.92.025002}{Secure quantum key distribution with realistic devices. Reviews of Modern Physics, 92(2), p.025002.}

\bibitem{Lo2014} Lo, H.K., Curty, M. and Tamaki, K., 2014. 
\href{https://doi.org/10.1038/nphoton.2014.149}{Secure quantum key distribution. Nature Photonics, 8(8), pp.595-604.}

\bibitem{Zapatero2025}Zapatero, V., Navarrete, \'A. and Curty, M., 2025. 
\href{https://doi.org/10.1002/qute.202300380}{Implementation security in quantum key distribution. Adv Quantum Technol. {\bf{8}}.2, 2300380.}

\bibitem{Jain2011} Jain, N.,  Wittmann, C., Lydersen, L., Wiechers, C., Elser, D., Marquardt, C., Makarov, V and Leuchs, G., 2011. 
\href{https://doi.org/10.1103/PhysRevLett.107.110501}{Device Calibration Impacts Security of Quantum Key Distribution. Phys. Rev. Lett. 107, 110501.}


\bibitem{Koehler2020} Koehler-Sidki, A., Dynes, J. F.,  Paraïso, T.K., Lucamarini, M., Sharpe, A.W., Yuan, Z.L. and Shields, A. J., 2020. 
\href{https://doi.org/10.1063/1.5140548}{Backflashes from fast-gated avalanche photodiodes in quantum key distribution. Appl. Phys. Lett. 116, 154001.}

\bibitem{Lucamarini2015} Lucamarini, M., Choi, I., Ward, M., Dynes, J. F., Yuan, Z. and Shields, A. J., 2015. 
\href{https://doi.org/10.1103/PhysRevX.5.031030}{Practical Security Bounds Against the Trojan-Horse Attack in Quantum Key Distribution. Phys. Rev. X 5, 031030.}

\bibitem{Lydersen2010} Lydersen, L., Wiechers, C., Wittmann, C., Elser, D., Skaar, J. and Makarov, V., 2010. 
\href{https://doi.org/10.1038/nphoton.2010.214}{Hacking commercial quantum cryptography systems by tailored bright illumination. Nature Photonics volume 4, pages 686--689.}

\bibitem{Gerhardt2011} Gerhardt, I., Liu, Q., Lamas-Linares, A., Skaar, J., Kurtsiefer, C. and Makarov, V., 2011. 
\href{https://doi.org/10.1038/ncomms1348}{Full-field implementation of a perfect eavesdropper on a quantum cryptography system. Nature communications, 2(1), p.349.}

\bibitem{Campbell2017} Campbell, E.T., Terhal, B.M. and Vuillot, C., 2017. 
\href{https://doi.org/10.1038/nature23460}{Roads towards fault-tolerant universal quantum computation. Nature, 549(7671), pp.172-179.}

\bibitem{Tacchino2020} Tacchino, F., Chiesa, A., Carretta, S. and Gerace, D., 2020. 
\href{https://doi.org/10.1002/qute.201900052}{Quantum computers as universal quantum simulators: state-of-the-art and perspectives. Advanced Quantum Technologies, 3(3), p.1900052.}

\bibitem{BB841984} Bennett, C. H. and Brassard, G., 1984. 
\href{https://doi.org/10.1016/j.tcs.2014.05.025}{Quantum cryptography: public key distribution and coin tossing. In Proc. IEEE International Conference on Computers, Systems and Signal Processing, 175--179.}

\bibitem{BBM921992} Bennett, C.H., Brassard, G. and Mermin, N.D., 1992. 
\href{https://doi.org/10.1103/PhysRevLett.68.557}{Quantum cryptography without Bell’s theorem. Physical review letters, 68(5), p.557.}

\bibitem{Ekert1991} Ekert, A.K., 1991. 
\href{https://doi.org/10.1103/PhysRevLett.67.661}{Quantum cryptography based on Bell’s theorem. Physical review letters, 67(6), p.661.}

\bibitem{Scarani2009} Scarani, V., Bechmann-Pasquinucci, H., Cerf, N.J., Dušek, M., Lütkenhaus, N. and Peev, M., 2009. 
\href{https://doi.org/10.1103/RevModPhys.81.1301}{The security of practical quantum key distribution. Reviews of modern physics, 81(3), p.1301.}

\bibitem{Li2023} Li, W., Zhang, L., Tan, H., Lu, Y., Liao, S.K., Huang, J., Li, H., Wang, Z., Mao, H.K., Yan, B. and Li, Q., 2023. 
\href{https://doi.org/10.1038/s41566-023-01166-4}{High-rate quantum key distribution exceeding 110 Mb s--1. Nature Photonics, 17(5), pp.416-421.}

\bibitem{Sharma2021} Sharma, P., Agrawal, A., Bhatia, V., Prakash, S. and Mishra, A.K., 2021. 
\href{https://doi.org/10.1109/OJCOMS.2021.3106659}{Quantum key distribution secured optical networks: A survey. IEEE Open Journal of the Communications Society, 2, pp.2049-2083.}

\bibitem{Tang2016} Tang, Y.L. et al., 2016. 
\href{https://doi.org/10.1103/PhysRevX.6.011024}{Measurement-device-independent quantum key distribution over untrustful metropolitan network. Phys. Rev. X, vol. 6, no. 1, pp. 1--8, Mar. 2016.}

\bibitem{Cao2021} Cao, Y., Zhao, Y., Li, J., Lin, R., Zhang, J. and Chen, J., 2021. 
\href{https://doi.org/10.1109/JSAC.2021.3064662}{Hybrid trusted/untrusted relay-based quantum key distribution over optical backbone networks. IEEE Journal on Selected Areas in Communications, 39(9), pp.2701-2718.}

\bibitem{Braunstein2012} Braunstein, S. L. and Pirandola, S., 2012. 
\href{https://doi.org/10.1103/PhysRevLett.108.130502}{Side-channel-free quantum key distribution. Phys. Rev. Lett. {\bf 108}, 130502.}

\bibitem{Lo2012} Lo, H.-K., Curty, M. and Qi, B., 2012. 
\href{https://doi.org/10.1103/PhysRevLett.108.130503}{Measurement-device-independent quantum key distribution. Phys. Rev. Lett. 108, 130503.}

\bibitem{Lucamarini2018} Lucamarini, M., Yuan, Z. L., Dynes, J. F. and Shields, A. J., 2018. 
\href{https://doi.org/10.1038/s41586-018-0066-6}{Overcoming the rate-distance limit of quantum key distribution without quantum repeaters. Nature 557, 400--403.}

\bibitem{Mayers1998} Mayers, D. and Yao, A., 1998. 
\href{https://doi.org/10.1109/SFCS.1998.743501}{Quantum cryptography with imperfect apparatus. Proc. 39th Annual Symposium on Foundations of Computer Science 503--509 (IEEE).}

\bibitem{Gonzales2021} Gonzales-Ureta, J.R., Predojevi{\'c}, A. and Cabello, A., 2021. 
\href{https://doi.org/10.1103/PhysRevA.103.052436}{Device-independent quantum key distribution based on Bell inequalities with more than two inputs and two outputs. Physical Review A, 103(5), p.052436.}

\bibitem{Holz2020} Holz, T., 2020. Device-independent Quantum Key Distribution and the Role of Bell Nonlocality (Doctoral dissertation, Dissertation, Düsseldorf, Heinrich-Heine-Universität, 2019). 

\bibitem{Shannon2020} Shannon, K., Towe, E. and Tonguz, O.K., 2020. 
\href{https://doi.org/10.48550/arXiv.2003.07907}{On the use of quantum entanglement in secure communications: a survey. arXiv preprint arXiv:2003.07907.}

\bibitem{Cao2022} Cao, Y., Zhao, Y., Wang, Q., Zhang, J., Ng, S.X. and Hanzo, L., 2022. 
\href{https://doi.org/10.1109/COMST.2022.3144219}{The evolution of quantum key distribution networks: On the road to the qinternet. IEEE Communications Surveys \& Tutorials, 24(2), pp.839-894.}

\bibitem{Zapatero2023} Zapatero, V., van Leent, T., Arnon-Friedman, R., Liu, W.Z., Zhang, Q., Weinfurter, H. and Curty, M., 2023. 
\href{https://doi.org/10.1038/s41534-023-00684-x}{Advances in device-independent quantum key distribution. npj Quantum Information, 9(1), p.10.}

\bibitem{Renner2008} Renner, R., 2008. 
\href{https://doi.org/10.1142/S0219749908003256}{Security of quantum key distribution. International Journal of Quantum Information, 6(01), pp.1-127.}

\bibitem{Portmann2014} Portmann, C. and Renner, R., 2014. 
\href{https://doi.org/10.48550/arXiv.1409.3525}{Cryptographic security of quantum key distribution. arXiv preprint arXiv:1409.3525.}

\bibitem{Portmann2021} Portmann, C. and Renner, R., 2021. 
\href{https://doi.org/10.1103/RevModPhys.94.025008}{Security in quantum cryptography. Reviews of Modern Physics, 94, 025008.}

\bibitem{Ferradini2025} Ferradini, C., Sandfuchs, M., Wolf, R. and Renner, R., 2025. 
\href{https://doi.org/10.48550/arXiv.2509.13405}{Defining security in Quantum Key Distribution. Preprint.}

\bibitem{Yuen2016} Yuen, H.P., 2016. 
\href{https://doi.org/10.1109/ACCESS.2016.2528227}{Security of quantum key distribution. IEEE Access, 4, pp.724-749.}

\bibitem{Fung2010} Fung, C.H.F., Ma, X. and Chau, H.F., 2010. 
\href{https://doi.org/10.1103/PhysRevA.81.012318}{Practical issues in quantum-key-distribution postprocessing. Physical Review A, 81(1), p.012318.}

\bibitem{Renner2005} Renner, R., Gisin, N. and Kraus, B., 2005. 
\href{https://doi.org/10.1103/PhysRevA.72.012332}{Information-theoretic security proof for quantum-key-distribution protocols. Physical Review A 72, no. 1: 012332.}

\bibitem{Wiesemann2026} Wiesemann, J., Krause, J., Tupkary D., L\"utkenhaus, N., Rusca, D. and Walenta, N., 2026. 
\href{https://doi.org/10.22331/q-2026-03-23-2037}{A consolidated and accessible security proof for finite-size decoy-state quantum key distribution. Quantum 10, 2037.}

\bibitem{Mannalath2025} Mannalath, V., Zapatero, V. and Curty, M., 2025. 
\href{https://doi.org/10.1103/l735-x48g}{Sharp finite statistics for Quantum Key Distribution. Phys. Rev. Lett. {\bf 135}, 020803.}

\bibitem{Kamin2026} Kamin, L., Tupkary, D. and L\"utkenhaus, N., 2026. 
\href{https://doi.org/10.1103/48xf-my6t}{Improved finite-size effects in quantum key distribution with applications to decoy-state protocols. Phys. Rev. Research {\bf 8}, 013332.}

\bibitem{Cai2009} Cai, R.Y. and Scarani, V., 2009. 
\href{https://doi.org/10.1088/1367-2630/11/4/045024}{Finite-key analysis for practical implementations of quantum key distribution. New Journal of Physics, 11(4), p.045024.}

\bibitem{Corrigan2019} Corrigan-Gibbs, H., 2019. Protecting Privacy by Splitting Trust. PhD thesis, Stanford University.

\bibitem{Denzel2018} Denzel, M., 2018. Malware Tolerance: Distributing Trust over Multiple Devices. PhD thesis, University of Birmingham. 

\bibitem{SplitTrust2015} Dukes, C.W., 2015. Committee on National Security Systems (CNSS) Glossary, CNSSI No. 4009. DoD Ft Meade. 

\bibitem{Cleghorn2013} Cleghorn, L., 2013. 
\href{https://doi.org/10.4236/jis.2013.43017}{Network defense methodology: A comparison of defense in depth and defense in breadth. Journal of Information Security Vol. 4 No. 3.}

\bibitem{nist2017} Stouffer, K., Zimmerman, T., Tang, C., Lubell, J., Cichonski, J. and McCarthy, J., 2017. 
\href{https://doi.org/10.6028/NIST.IR.8183r1}{Cybersecurity Framework Manufacturing Profile. US Department of Commerce, National Institute of Standards and Technology.}

\bibitem{Biham1998} Biham, E., Boyer, M., Brassard, G., van der Graaf, G. and Mor, T., 2002. 
\href{https://doi.org/10.1007/s00453-002-0973-6}{Security of quantum key distribution against all collective attacks. Algorithmica, 34, pp.372-388.}

\bibitem{Tupkary2024} Tupkary, D., Tan, E. Y.-Z. and L\"utkenhaus, N., 2024. 
\href{https://doi.org/10.1103/PhysRevResearch.6.023002}{Security proof for variable-length quantum key distribution. Phys. Rev. Research {\bf 6}, 023002.}

\bibitem{hwang2003} Hwang, W.-Y., 2003. 
\href{https://doi.org/10.1103/PhysRevLett.91.057901}{Quantum key distribution with high loss: toward global secure communication. Physical Review Letters, Vol.91 {\bf 5}.}

\bibitem{lo2004} Lo, H.-K., 2004. 
\href{https://doi.org/10.1109/ISIT.2004.1365174}{Quantum key distribution with vacua or dim pulses as decoy states. Int. Symp. on Information Theory pp 137.}

\bibitem{ma2005} Ma, X., Qi, B., Zhao, Y. and Lo H.K., 2005. 
\href{https://doi.org/10.1103/PhysRevA.72.012326}{Practical decoy state for quantum key distribution. Phys. Rev. A. {\bf 72} 012326.}

\bibitem{caoetal} Cao, Z., Zhang, Z., Lo, H.K. and Ma, X., 2015. 
\href{https://doi.org/10.1088/1367-2630/17/5/053014}{Discrete-phase-randomized coherent state source and its application in quantum key distribution, New J. Phys., {\bf 17}.}

\bibitem{Curras2024} Curr\'as-Lorenzo, G., Nahar, S., L\"utkenhaus, N., Tamaki, K. and Curty, M., 2024.
\href{https://doi.org/10.1088/2058-9565/ad141c}{Security of quantum key distribution with imperfect phase randomisation. Quantum Sci. Technol. {\bf 9} 015025.}

\bibitem{tomamichelrenner} Tomamichel, M. and Renner R., 2011. 
\href{https://doi.org/10.1103/PhysRevLett.106.110506}{The uncertainty relation for smooth entropies. Physical review letters 106.11: 110506.}

\bibitem{TomamichelThesis} Tomamichel, M., 2012. 
\href{https://doi.org/10.3929/ethz-a-7356080}{A framework for non-asymptotic quantum information theory. arXiv preprint arXiv:1203.2142 (Thesis).}

\bibitem{Zhangetal} Zhang, Y., Coles, P.J., Winick, A., Lin, J. and Lütkenhaus, N., 2021. 
\href{https://doi.org/10.1103/PhysRevResearch.3.013076}{Security proof of practical quantum key distribution with detection-efficiency mismatch. Physical Review Research, 3(1), p.013076.}

\bibitem{coverthomas} Cover, T. and Thomas, J., 2006.
\href{https://doi.org/10.1002/0471200611}{Elements of Information Theory - 2nd edition. Wiley Interscience.}

\bibitem{nistzerotrust} Rose, S., Borchert, O., Mitchell, S. and Connelly, S., 2020. 
\href{https://doi.org/10.6028/NIST.SP.800-207}{Zero trust architecture. NIST Special Publication 800 (2020): 207.}

\end{thebibliography}
\end{document}